\documentclass[aps,prb,twocolumn,notitlepage,showpacs,superscriptaddress,am]{revtex4-2}%
\usepackage{graphicx}
\usepackage{amsmath}
\usepackage{amssymb}
\usepackage{color}
\usepackage{mhchem}
\usepackage{graphicx}
\usepackage{wrapfig}
\usepackage{amsfonts}%
\usepackage[breaklinks=true,colorlinks=true,linkcolor=blue,urlcolor=blue,citecolor=blue]{hyperref}

\providecommand{\U}[1]{\protect\rule{.1in}{.1in}}

\def\aI3{$\alpha$-I$_3$}

\def\ohm-1m-1{$\Omega^{-1}$m$^{-1}$}
\def\mWK2m{mWK$^{-2}$m$^{-1}$}

\def\EF{$E_{\rm F}$}

\def\niinsn{Ni$_3$In$_{1-x}$Sn$_x$}
\def\nige{Ni$_3$Ge}

\def\niau{Ni$_x$Au$_{1-x}$}

\def\nicu{Ni$_x$Cu$_{1-x}$}

\usepackage{xcolor}

\makeatletter
\def\@caption@fignum@sep{\,}
\def\fnum@figure{\sffamily\textbf{Fig.\,\thefigure.\,}}
\makeatother

\begin{document}
\title{\sffamily Metallic Thermoelectrics: \textit{Scattering} back to the metal age}

\author{\sffamily Andrej Pustogow}
\thanks{\sffamily\textbf{pustogow@ifp.tuwien.ac.at, fgarmroudi@lanl.gov}}
\affiliation{\sffamily Institute of Solid State Physics, TU Wien, 1040 Vienna, Austria}
\author{\sffamily Fabian Garmroudi}
\thanks{\sffamily\textbf{pustogow@ifp.tuwien.ac.at, fgarmroudi@lanl.gov}}
\affiliation{\sffamily Materials Physics Applications -- Quantum, Los Alamos National Laboratory, Los Alamos, NM, USA}

\begin{abstract} 
\begin{wrapfigure}{r}{0.35\textwidth}
    \vspace{-1.5em}
    \hspace{-13em}
\setlength{\columnsep}{6pt}
\includegraphics[width=0.36\textwidth]{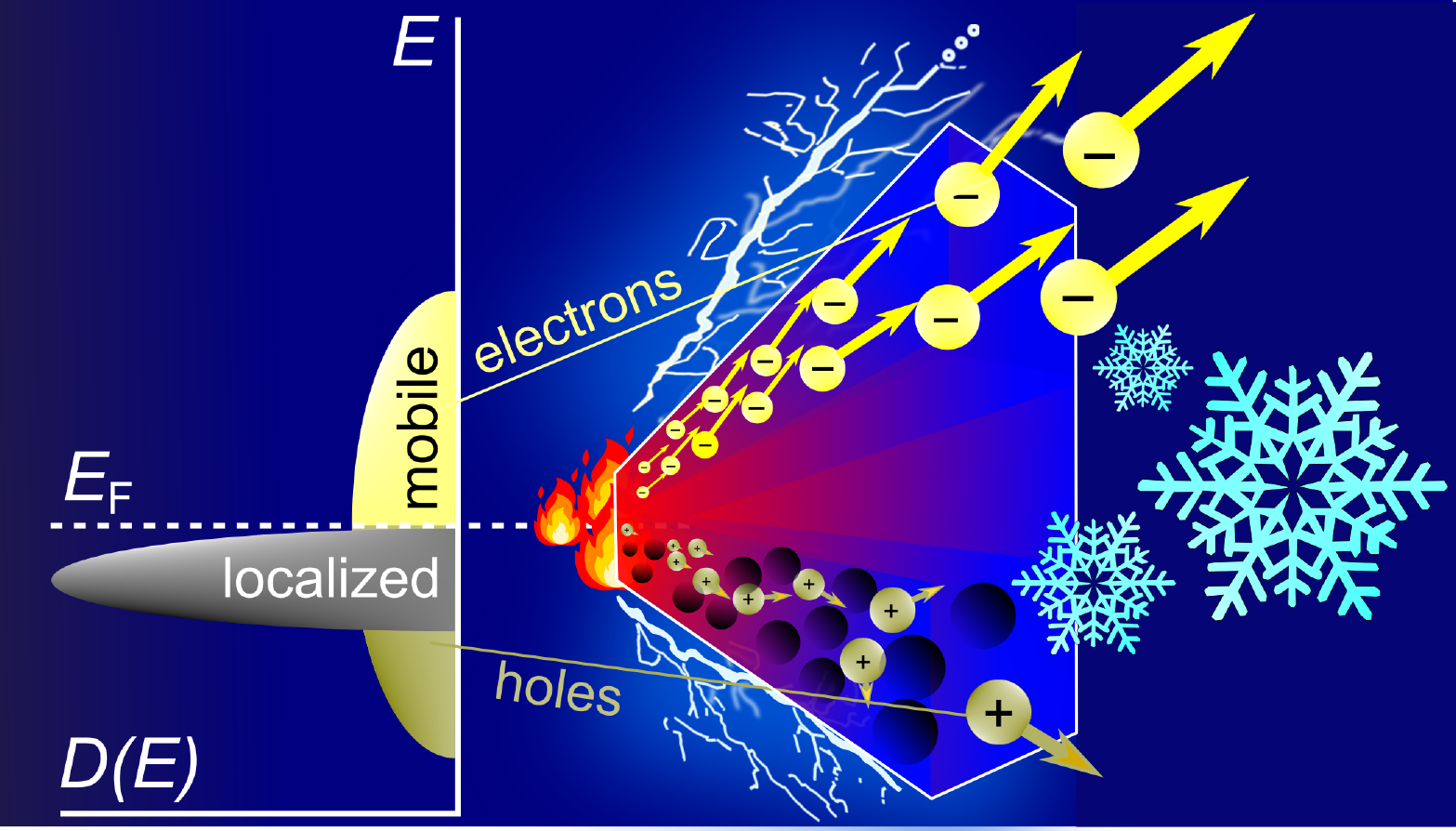}
    \vspace{-1em}
\end{wrapfigure}\noindent \textbf{CONSPECTUS:} Thermoelectricity was first discovered in metals over two centuries ago and, historically, metallic conductors played a central role in the early study of the conversion between heat and electricity. Over time, however, research shifted toward semiconductors, whose larger Seebeck coefficients and tunable carrier concentrations offered a more promising and straightforward route to high thermoelectric performance. Metals consequently became a less explored class of thermoelectric materials, despite their high electrical conductivity and potential device-related advantages in mechanical robustness, machinability, and electrical contact formation. Their intrinsically small Seebeck effect, together with substantial electronic heat conduction, has long been viewed as a fundamental limitation. Recent advances in materials design, however, motivate a fresh, renewed look at \textit{metallic thermoelectrics}. Rather than relying solely on reducing lattice thermal conductivity and conventional band engineering that have been regularly applied to semiconductors, we explore how energy-dependent scattering can enhance the Seebeck coefficient of metals while retaining their high electrical conductivity. In our approach, a narrow band of electronic states positioned asymmetrically relative to the Fermi energy selectively scatters carriers from a broader conduction band via interband scattering. This energy filtering effect, intrinsic to the electronic structure, modifies the energy dependence of electronic transport and can increase the Seebeck coefficient, $S$, without requiring a comparable reduction in electrical conductivity, $\sigma$, as in semiconductors. Moreover, due to the Wiedemann--Franz law, thermal transport in good metallic conductors is dominated by the electronic part and lattice heat transport---especially at high temperatures, $T\gtrsim300\,$K---need not be tuned extensively. This reduces the multidimensional thermoelectric optimization problem encountered in semiconductors to the sole challenge of identifying metals with suitable electronic structures featuring a large Seebeck effect via this mechanism.
We point out that the fundamental constraint of semiconductors, where both $S$ and $\sigma$ are optimized by tuning the same conducting states, is overcome in metals because $S$ (emerging from the scattering into a localized narrow band) and $\sigma$ (determined by the properties of another high mobility conducting band) can be tuned independently on two (or more) distinct bands.
\noindent In this Account, we describe how our interest in metals led us to investigate this alternative route to high thermoelectric performance. Based on our work on metallic thermoelectric materials, we examine the relationship between narrow electronic bands, carrier scattering, and measured transport properties, highlighting both the opportunities and the challenges of this approach. We also consider the conditions required to preserve high conductivity, including the role of band alignment and the limitations of this new tuning concept. Finally, we outline how electronic-structure engineering may help reopen metals as a class of thermoelectric materials, expanding the design space beyond the conventional semiconductor-centered paradigm. By treating energy-dependent scattering as a previously underappreciated design variable, metallic systems may therefore offer new opportunities for thermoelectric energy conversion and thermal management.
\end{abstract}

\maketitle
\noindent \textbf{\sffamily 1.\,\,\,INTRODUCTION}
\vspace*{0.2cm}

\noindent More than 200 years ago, in 1821, Seebeck first discovered the thermoelectric (TE) effect by joining two dissimilar metals held at different temperatures, causing a nearby compass needle to deflect \cite{seebeck1822ueber,seebeck1895magnetische}. Historically, thermoelectricity has played a central role in probing and understanding the electronic structure of the transition metals and their alloys \cite{dewar1895v,mott1935discussion,mott1936resistance,blatt1964thermoelectric,blatt1976thermoelectric,blatt2012thermoelectric,barnard1974thermoelectricity,butler1984calculated,stocks1982mass} as well as in investigating correlated phenomena, such as the Kondo effect, in metallic $f$-electron materials \cite{maekawa1986thermopower,fischer1989thermoelectric,behnia2004thermoelectricity}. By the mid-20th century, however, following the seminal work of Ioffe and others~\cite{ioffe1932problem,ioffe1959semiconductor,goldsmid1954us}, research increasingly shifted towards semiconductors \cite{snyder2008complex} and the goal of utilizing TE materials for energy conversion and cooling applications. Today, against the backdrop of growing global energy demands and the urgent need to improve energy efficiency, TE technologies more than ever would offer an attractive route to converting heat directly into electricity and vice versa.\cite{pourkiaei2019thermoelectric,Shi2020,pecunia2023roadmap,bos20262026}. Unlike conventional power-generation and cooling technologies, TE devices operate without moving parts such as turbines, pumps, or compressors. 
\begin{figure*}[t!]
\centering
\includegraphics[width=0.98\textwidth]{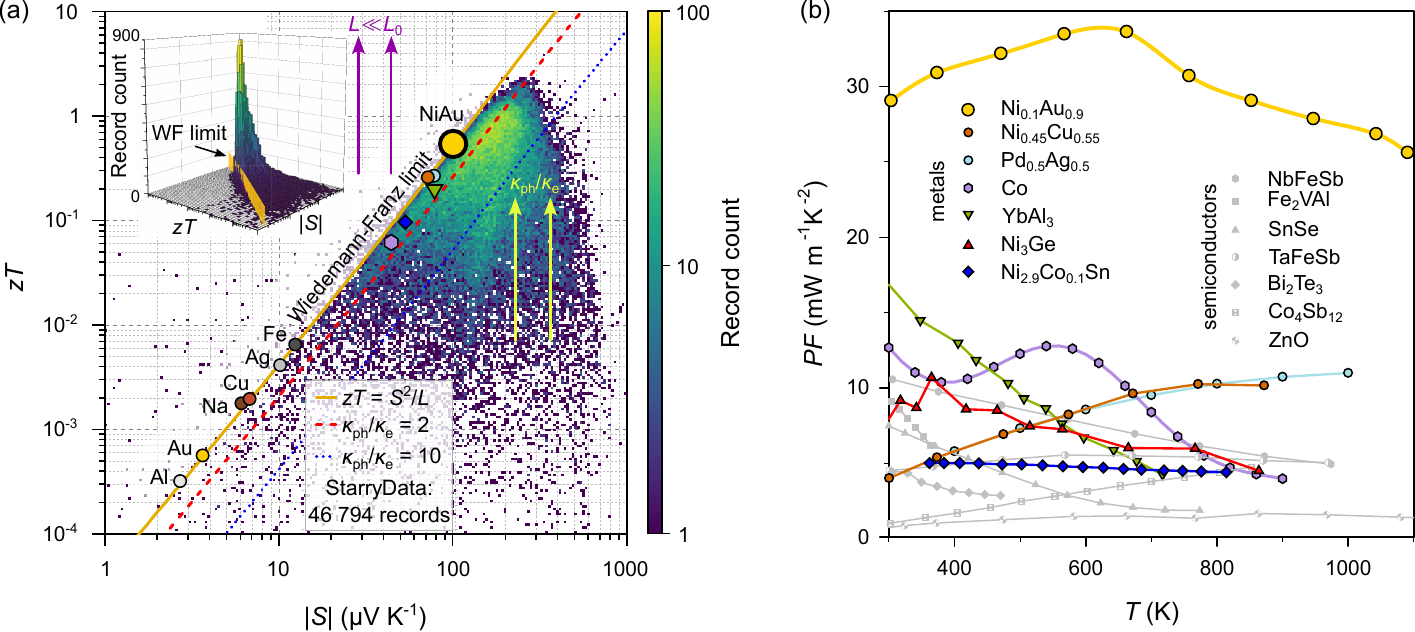}
\caption{\textbf{\sffamily Thermoelectric performance of metallic thermoelectrics compared to state-of-the-art semiconducting thermoelectrics.} 
(a) Wiedemann-Franz (WF) plot of thermoelectrics (figure adapted from \cite{serhiienko2026breaking} and \cite{garmroudi2023high}). Universal scaling $zT\propto S^2/L$ defines the TE performance in metals, where $\kappa=L\sigma T$ due to the WF law ($L$ is the Lorenz number). Conventional semiconductors like Si\,\cite{stranz2013thermoelectric} and Ge\,\cite{ohishi2016thermoelectric} 
exihibt $zT$ orders of magnitude below $S^2/L$ due to $\kappa_\text{ph}\gg\kappa_\text{e}$ (see \autoref{WF ZT}). Even though state-of-the-art semiconductors have been heavily tuned with respect to $\kappa_\text{ph}$ (yellow vertical arrows), they still have several times lower $zT$ compared to the \textit{metallic limit} $S^2/L$, where TE performance is optimal for a given value of $S$, as can be seen by clustering of the data points between $\kappa_\text{ph}/\kappa_\text{e}=2-10$. Good metals are close to the WF limit and do not require extensive tuning of $\kappa_\text{ph}/\kappa_\text{e}$, but instead benefit from tuning of electronic scattering that can enhance their $|S|$. Data points lying significantly above the yellow line represent violations of the WF law, $L\ll L_0$ (vertical purple arrows), signifying either measurement artifacts or unconventional transport physics that should be investigated further. Inset shows a 3D plot of the same data, with scales corresponding to those in the main panel (a).
(b) Power factor of Ni$_{0.1}$Au$_{0.9}$ and other metallic thermoelectrics (colored symbols) with high power factors \cite{rowe2002electrical,ho1993thermoelectric,mao2015high,watzman2016magnon,garmroudi2025energy,mehnert2026enhanced} versus various state-of-the-art thermoelectric semiconductors (grey symbols) \cite{ohtaki1996high,wang2008enhanced,shi2011multiple,he2016achieving,cha2019ultrahigh,zhu2019discovery,garmroudi2021boosting,Qin2021}. Figure adapted from \cite{garmroudi2023high}.
}
\label{intro_PF-zT}
\end{figure*}
Thermoelectrics excel due to their extraordinary reliability and long lifetime as well as the possibility to construct small, modular devices \cite{Nolas1999}.  

Despite decades of successful use in aerospace applications, the widespread adoption of TE technologies remains limited by their relatively low efficiency and power output, as well as challenges in materials processing and device fabrication \cite{yan2022high}. For example, Peltier cooling remains largely confined to niche applications where compactness and precise temperature control are particularly valuable, including infant cooling blankets and portable refrigerators~\cite{Shi2020}, because conventional vapor-compression refrigeration generally offers higher efficiency.

From a materials design perspective, a high efficiency is realized in a material with a low thermal conductivity $\kappa$, a large electrical conductivity $\sigma$, and a large Seebeck coefficient $S=-U_\text{TE}/\Delta T|_{\textbf{J}=0}$; the latter is defined as the ratio of the built up thermovoltage $U_\text{TE}$ in a material and the temperature difference $\Delta T$ at open-circuit conditions $\textbf{J}=0$. These requirements are summarized in the dimensionless figure of merit

\begin{equation}
    zT=\frac{S^2\sigma}{\kappa}T=\frac{S^2\sigma}{\kappa_\text{ph}+\kappa_\text{e}}T\,,
    \label{ZT definition}
\end{equation}

\noindent with $\kappa_\text{ph}$ and $\kappa_\text{e}$ representing contributions of the thermal conductivity arising from phonons and electrons, which are usually the dominant heat-carrying quasiparticles. The term $PF$\,$=$\,$S^2\sigma$ is called the power factor. Using the Wiedemann--Franz (WF) law $\kappa_\text{e}=L\,\sigma\,T\,$, with $L$ the Lorenz number, one obtains

\begin{equation}
zT=\frac{S^2}{L}\frac{1}{1+\kappa_\text{ph}/\kappa_\text{e}}\,.
\label{WF ZT}
\end{equation}

\noindent In the metallic limit, $\kappa_\text{e}\gg \kappa_\text{ph}$, this then yields 

\begin{equation}
zT=\frac{S^2}{L}\,,
\label{WF limit}
\end{equation}

\noindent which we refer to as the \textit{Wiedemann--Franz limit} or the \textit{metallic limit}. As illustrated in \autoref{intro_PF-zT}a, indeed most metals collapse on this line in a log-log plot of $zT$ vs $\vert S \vert$. Moreover, \autoref{WF limit} states that the maximum $zT$ which can be obtained for any given $S$ depends only on the Lorenz number, which is a constant in good metals 

\begin{equation}
L=L_0=\frac{\pi^2}{3}\left(\frac{k_\text{B}}{e}\right)^2\approx 2.44\times 10^{-8}\,\text{W}\,\Omega\,\text{K}^{-2}\,,
\label{Lorenznumber}
\end{equation}

\noindent and can be usually approximated in semiconductors by $L=1.5\,+\,\exp[-|S|/116]\,$, where $|S|$ is the absolute Seebeck coefficient in units of microvolts per kelvin~\cite{Kim2015}. From the perspective of thermoelectric energy conversion, ideally heat transport in the material is dominated by charge-carrying quasiparticles. These quasiparticles contribute simultaneously to heat transport and electrical power generation (or Peltier cooling), whereas heat carried by charge-neutral excitations, such as phonons, magnons, or electron--hole pair excitations, does not contribute directly to either process and thus reduces the thermoelectric efficiency. We note that this consideration does not apply, however, to applications involving heat pumping along the natural heat flow direction, from the hot towards the cold side, such as above-ambient-temperature active cooling of microchips, for which both a large thermal conductivity and a high power factor are desirable \cite{zebarjadi2015electronic,adams2019active,mao2021thermoelectric,liang2026design}.

\autoref{intro_PF-zT}a shows $zT$ of approximately $5\times10^4$ thermoelectric materials from the open-access StarryData2 database \cite{katsura2019data,katsura2025starrydata}, plotted as a function of $|S|$ \cite{serhiienko2026breaking}. This ``Wiedemann--Franz plot'' (WF plot), introduced in our recent works on metallic thermoelectrics~\cite{serhiienko2026breaking,garmroudi2023high}, provides various interesting insights. On the one hand, one can see that the past century of thermoelectric investigations focused on materials with Seebeck coefficient around $S$\,$=$\,$2k_\text{B}/e$\,$\approx$\,$170\,\mu$V\,K$^{-1}$, where previous works identified the optimum performance in a single-parabolic-band acoustic-phonon scattering approximation~\cite{zhang2020electronic}.
On the other hand, the WF plot reveals that the vast majority of thermoelectric materials investigated to date fall substantially below the metallic limit defined by \autoref{WF limit} (yellow solid line in \autoref{intro_PF-zT}a). Indeed, even state-of-the-art thermoelectric semiconductors, despite extensive optimization and often ultralow $\kappa_\text{ph}$, typically exhibit $\kappa_\text{ph}/\kappa_\text{e}\approx 2-10$, i.e., phonon thermal conductivities several times larger than the electronic contribution required to reach the Wiedemann--Franz limit. Further reductions in $\kappa_\text{ph}$ are likely to become increasingly difficult due to fundamental constraints, including intrinsic lower bounds on lattice thermal conductivity and trade-offs between carrier mobility and phonon transport in nanostructured and disordered materials \cite{zhu2017compromise,garmroudi2025decoupled}. Metals, by contrast, benefit from their much larger electrical conductivity $\sigma$ and, consequently, electronic thermal conductivity $\kappa_\text{e}$, allowing them to approach the Wiedemann--Franz limit without requiring exceptionally low $\kappa_\text{ph}$. Indeed, most metallic elements and their alloys satisfy \autoref{WF ZT} at sufficiently high temperatures, as illustrated by the data points lying along the yellow solid line in \autoref{intro_PF-zT}a. The optimization of metallic thermoelectrics thus largely reduces to maximizing a single parameter: the Seebeck coefficient. In the following, we discuss \emph{interband scattering} as an emerging and particularly promising strategy for achieving large $|S|$ in metallic materials \cite{garmroudi2023high,graziosi2024materials,garmroudi2025energy,garmroudi2025topological,iwasaki2026scattering}. The largest Seebeck coefficients and $zT$ values achieved through this approach are found in simple binary Ni--Au alloys (yellow circle in \autoref{intro_PF-zT}a) \cite{garmroudi2023high}. These materials also exhibit the highest thermoelectric \textit{PF} reported to date for bulk materials above room temperature (see \autoref{intro_PF-zT}b), reaching up to $34\,\mathrm{mW\,m^{-1}\,K^{-2}}$---approximately an order of magnitude larger than the \textit{PF} of most state-of-the-art thermoelectric semiconductors.

\vspace*{0.2cm}
\noindent \textbf{\sffamily 2.\,\,\,INTRINSIC ENERGY FILTERING FROM INTERBAND SCATTERING}
\vspace*{0.2cm}

\noindent It was realized early on that some metals, such as the group 10 transition metals, exhibit significantly larger $\vert S\vert$ than others. Already in 1936, Mott investigated the thermoelectric properties of the transition metals and explained the strongly enhanced $\vert S\vert$ in alloys between palladium and silver in terms of a simple model that takes into account the interband scattering between $s$ and $d$ electrons in these systems \cite{mott1935discussion,mott1936resistance,blatt1964thermoelectric,blatt2012thermoelectric}. In Mott's model, the $s$ electrons display much higher conductivity than the holes in the nearly fully filled Pd $d$ shell, i.e. $\sigma_s\gg\sigma_d$. The electrical conductivity and Seebeck coefficient are then given by

\begin{equation}
    \sigma=\sigma_s+\sigma_d\approx \sigma_s\,,\\\quad
S=\frac{S_s\sigma_s+S_d\sigma_d}{\sigma}\approx S_s\,.
\label{Mott-s-d}
\end{equation}

\noindent Both $\sigma$ and $S$ can be expressed as energy integrals over a function $\Sigma(E)$, which is often referred to as the transport distribution function or energy-dependent conductivity. In Boltzmann theory and assuming an isotropic, spherical Fermi surface, $\Sigma(E)$ is given by 

\begin{equation}
\Sigma(E)=D(E)\,\tau(E)\,v^2(E)
\label{Transport function}
\end{equation}

\noindent where $D(E)$ is the energy-dependent density of states, $\tau(E)$ the charge-carrier relaxation time, and $v^2(E)$ represent the squared group velocities~\cite{Gorai2017}. The energy-dependent profile of $\Sigma(E)$ directly determines $\sigma$ and $S$ via 

\begin{equation}
\sigma=L_{0}\,,\quad S=-\frac{1}{eT}\frac{L_1}{L_0}\,
\label{Seebeck&conductivity}
\end{equation}
\noindent with the transport integrals
\begin{equation}
L_n= \int_{-\infty}^{\infty}\Sigma(E)(E-\mu)^n\left(\frac{-\partial f}{\partial E}\right)dE\,.
\label{transportintegral}
\end{equation}

\begin{figure}[t!]
\centering
 \includegraphics[width=0.45\textwidth]{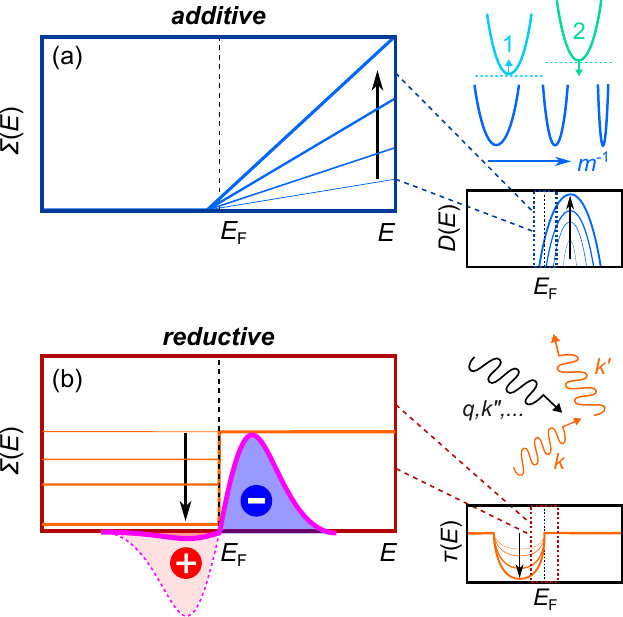}
\caption{\textbf{\sffamily Additive versus reductive band engineering.} Electronic tuning of TE properties can be achieved either (a) by adding up conductivity nearby $E_\text{F}$ to increase the slope of $\Sigma(E)$ around $E_\text{F}$, or (b) by starting from a large, but nearly energy-independent $\Sigma(E)$, as seen in most metals with nearly half-filled bands, and selectively reducing the conductivity on one side of $E_\text{F}$. In a real system, \textit{additive} engineering of $\Sigma(E)$ illustrated in (a) can be achieved by converging multiple conducting bands (provided interband scattering is weak), or by reducing the band effective mass, thereby increasing carrier mobility. \textit{Reductive} engineering of $\Sigma(E)$ sketched in (b) requires selectively suppressing the conductivity, which can be achieved by scattering charge carriers in a given energy interval off other quasiparticles (phonons, magnons, electrons, etc.) or even off static impurities or adequately engineered nanostructures, yielding an energy filtering effect.
}
\label{add-subtract}
\end{figure}

\begin{figure*}[t!]
\centering
 \includegraphics[width=0.97\textwidth]{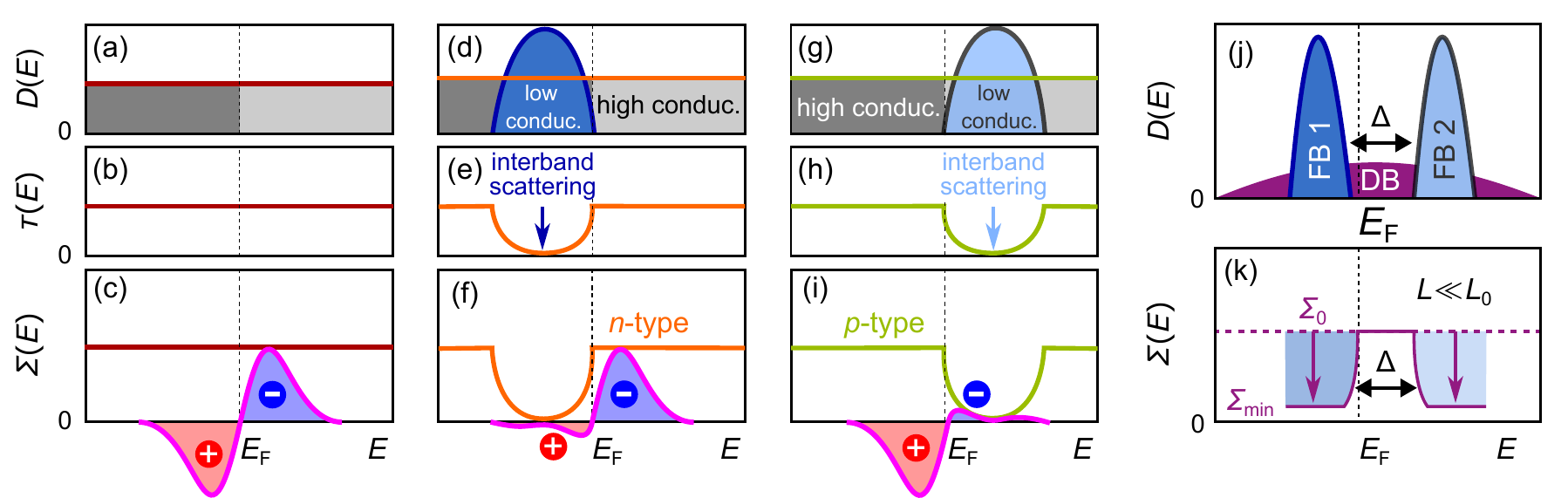}
\caption{\textbf{\sffamily Intrinsic energy filtering via interband scattering in metallic thermoelectrics.}  
Common metals like Cu or Ag exhibit featureless (a) $D(E)$ and (b) $\tau(E)$ around $E_\text{F}$, yielding (c) energy-independent $\Sigma(E)\approx\Sigma_0$ and small $S$ [see also dashed line in (k)]. (d-f) Interband scattering between a mobile conduction band (orange) near half filling and a more localized, almost fully filled band (blue) yields a strong energy dependence of $\tau(E)$ and $\Sigma(E)$ around $E_\text{F}$, hence large negative $S$ like in \niau\ \cite{Garmroudi2023}. (g-i) In the same manner, $p$-type behavior can be realized by interband scattering at $E>$ $E_\text{F}$ , when a more localized, almost unfilled band overlaps with the dispersive half-filled band above $E_\text{F}$. (j) Two flat bands (FBs) separated by an energy scale $\Delta$ and overlapping with a nearly half-filled dispersive band (DB), can yield (k) a pseudo-boxcar-like $\Sigma(E)$, where conductivity is large within the energy window set by $\Delta$, but small where the two FBs overlap with the DB. Such a $\Sigma(E)$ profile provides a route towards $L\ll L_0$ as carriers further away from $E_\text{F}$ contribute more to heat transport compared to carriers with energies at $E_\text{F}$.}
\label{scattering-DOS}
\end{figure*}

\noindent The antisymmetric factor $(E-\mu)$ in the expression for $L_1$ highlights that a large Seebeck effect requires a pronounced energy dependence of $\Sigma(E)$ that is asymmetric about the chemical potential $\mu$. In doped semiconductors, this condition is readily fulfilled because $\mu$ typically lies close to a band edge, where the electronic density of states $D(E)$ and the squared carrier velocity $v^2(E)$ vary strongly with energy (see \autoref{add-subtract}a). The slope of $\Sigma(E)$ near the band edge largely determines the maximum achievable electronic thermoelectric performance and is directly related to the electronic quality factor and weighted mobility---quantities that are widely used to assess the intrinsic electronic quality of a band structure independent of carrier concentration \cite{pei2011convergence,zhang2020electronic,snyder2020weighted}. Accordingly, virtually all established approaches to semiconductor band engineering aim to increase $\Sigma(E)$ and its energy derivative, e.g., by converging multiple band minima/maxima in energy \cite{pei2011convergence,liu2012convergence,tang2015convergence,garmroudi2021boosting} or by enhancing carrier mobility \cite{zhan2024high,wang2025route,garmroudi2025thermoelectric,wang2026leveraging,garmroudi2026orbital}. We refer to these as \emph{additive} $\Sigma(E)$-engineering concepts, as they seek to locally enhance the magnitude of $\Sigma(E)$ via $D(E)$ and $v^2(E)$.
Another approach is the formation of an impurity band from a large number of defects within a band gap that dominates electrical transport when the number of impurities exceeds a percolation threshold as demonstrated previously in thermally quenched Fe$_2$VAl\,\cite{Garmroudi2022}, illustrated in the bottom right $D(E)$ in \autoref{add-subtract}a.

Metals, by contrast, typically have partially filled bands and a relatively weak energy dependence of $D(E)$ and $v^2(E)$ in the vicinity of $\mu$. For instance, the $s$-electron transport distribution function $\Sigma_s(E)$ in silver and the other group~11 elements is exceptionally large, accounting for their outstanding high electrical conductivity, yet varies only weakly with energy near $\mu$. Since the $s$ electrons dominate both the electrical conductivity and thermopower ($\sigma\approx\sigma_s$ and $S\approx S_s$, see \autoref{Mott-s-d}), what then accounts for the enhanced Seebeck effect in binary Ag--Pd alloys? Mott recognized that the relaxation time of the $s$ electrons, $\tau_s(E)$, acquires a pronounced energy dependence through interband scattering into the $d$ states \cite{mott1936resistance}. According to Fermi's golden rule, the scattering rate into a given band is proportional to the density of available final states and, assuming slowly varying scattering matrix elements, $\tau_{s\rightarrow d}^{-1}(E)\propto D_d(E)$. Because $D_d(E)$ varies strongly with energy near $\mu$, interband scattering can impose a pronounced energy dependence to $\tau_s(E)$ and, consequently, to $\Sigma_s(E)$. \autoref{scattering-DOS}d-f schematically illustrate this mechanism as encountered in $\mathrm{Pd}_x\mathrm{Ag}_{1-x}$ alloys. Interband scattering effectively ``filters out'' contributions to $\Sigma(E)$ at energies below $\mu$, resulting in a large negative Seebeck coefficient ($S<0$). Conversely, a positive Seebeck coefficient ($S>0$) can be obtained when the low-mobility band is positioned just above $\mu$, i.e., when it is nearly unoccupied. Crucially, $\Sigma(E)$ remains large in the energy range where the two bands do not overlap. This provides an alternative route to engineering $\Sigma(E)$ in metals. Rather than locally enhancing its magnitude, one starts from a large conductivity and selectively suppresses it over specific energy intervals. We refer to this approach as \emph{reductive} band engineering (see \autoref{add-subtract}b). In principle, two suitably positioned low-mobility flat bands (FBs) could even generate a pseudo-boxcar-shaped $\Sigma(E)$ \cite{garmroudi2025energy}, potentially enabling a substantial reduction of the Lorenz number below the Sommerfeld value $L_0$ (\autoref{scattering-DOS}j,k) \cite{serhiienko2026breaking}. 

Note that a simultaneous optimization of $S$ and $\sigma$ via the \textit{additive} approach (\autoref{add-subtract}a) in semiconductors is fundamentally constrained because both quantities rely on the same conducting states. We point out that metals do not suffer from such a limitation as (i) $\sigma$ is optimized by the conducting states, while (ii) a large Seebeck effect emerges from scattering tuning via an independent, narrow band with localized carriers that do not contribute to transport directly. This way, our novel paradigm of \textit{reductive} conductivity engineering in metallic thermoelectrics (\autoref{add-subtract}b) overcomes some of the inherent bounds encountered in semiconductors.\\

\noindent \textbf{\sffamily 3.\,\,\,HOW TO IDENTIFY PROMISING MATERIALS}
\vspace*{0.2cm}

\begin{figure*}[ptb]
\centering
\includegraphics[width=0.98\textwidth]{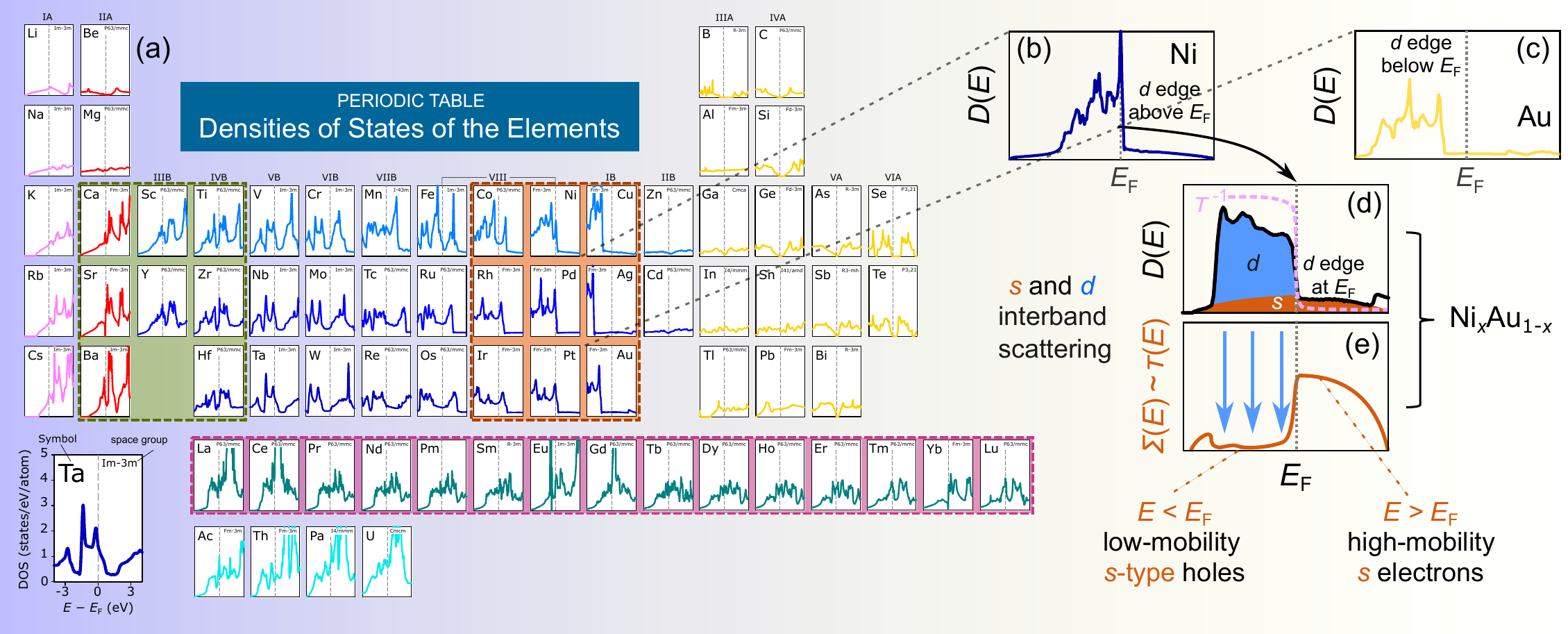}
\caption{\textbf{\sffamily Screening electronic structures for high-performance metallic thermoelectrics.} (a) Densities of states $D(E)$ near $E_\text{F}$ for the different elements of the periodic table. Computational data were taken from the Materials Project database for the experimentally observed room-temperature crystal structure under ambient conditions~\cite{Garmroudi2023}. (b) While the $d$ edge of Ni is above \EF, (c) the $d$ states are fully occupied and several eV below $E_{\rm F}$ in Au. (d) In Ni$_x$Au$_{1-x}$ and other alloys between group 10 and 11 elements the $d$ edge can be tuned precisely to $E_\text{F}$ \cite{Garmroudi2023}, yielding strong $s$--$d$ interband scattering with a steep slope of $\tau^{-1}$ at \EF. (e) As a result, $\tau(E)$, and thus $\Sigma(E)$, is small for holes below $E_\text{F}$ and high for electrons above \EF, yielding a large negative Seebeck effect. $p$-type analogues may be achieved by searching for compounds and alloys comprising early transition metals, such as Sc, Ti, etc., as well as Ca, Sr, Ba.
}
\label{periodic-table}
\end{figure*}

\noindent We next ask which metallic materials possess the electronic-structure ingredients required for strongly energy-dependent interband scattering and, consequently, a large Seebeck effect. \autoref{periodic-table}a summarizes the electronic structures of the elements in the vicinity of the Fermi energy \cite{garmroudi2023high}. Transition metals and $f$-electron systems exhibit substantially larger densities of states $D(E)$ than $p$-block elements or the early alkali and earth-alkaline metals, owing to the narrower bandwidths and greater spatial localization of their $d$ and $f$ orbitals. In particular, late transition metals from the Co and Ni groups feature partially filled $d$ bands whose edges can lie sufficiently close to the Fermi energy, $E_\text{F}=\mu(T\rightarrow 0)$, to be shifted across $\mu$ by chemical substitution. Indeed, alloys of group~10 with group~11 elements provide a convenient means of continuously tuning the position of the $d$-band edge relative to $\mu$. \autoref{periodic-table}b shows the density of states of paramagnetic Ni, where $\mu$ lies within the pronounced $d$-band peak. This large density of states satisfies the Stoner criterion, $I D(E_\text{F})>1$, where $I$ denotes the exchange interaction parameter, and drives the system towards ferromagnetic order. In Au, by contrast, the $d$ bands are fully occupied and $E_\text{F}$ resides within the much broader $s$ band, which has a substantially lower $D(E_\text{F})$ and higher carrier mobility (\autoref{periodic-table}c). Alloys of Ni and Au, $\mathrm{Ni}_x\mathrm{Au}_{1-x}$, therefore allow the $d$-band edge to be tuned relative to $E_\text{F}$ (\autoref{periodic-table}d), analogous to the $\mathrm{Pd}_x\mathrm{Ag}_{1-x}$ alloys discussed above \cite{garmroudi2023high}. The same interband-scattering mechanism, which is primarily governed by the available density of states determining the scattering phase space and is relatively insensitive to microscopic details, leads to a suppression of $\tau(E)$ and, consequently, strongly reduced $\Sigma(E)$ in energy regions with large $D(E)$ (\autoref{periodic-table}e). In the simplest approximation, this yields $\tau(E)\propto D^{-1}(E)$.
Note that here the total $D(E)$ is dominated by the $d$ states below $E_{\rm F}$, where $D_d\gg D_s$. In particular, the energy dependence $dD_s/dE$ of the conducting states does not contribute significantly to the Seebeck effect due to the very weak energy dependence of $D_s(E)$. Note, this is opposite to semiconductors, where the slope $dD(E)/dE$ of conducting states accounts for the large $S$.

The fact that this mechanism can account for the thermoelectric behavior of several alloy systems involving group~10 and group~11 elements is encouraging. However, it raises the question of whether interband-scattering-induced carrier filtering can also occur in clean, stoichiometric compounds without impurities and disorder. In a preliminary computational materials screening approach searching for metals with strongly energy-dependent $D(E)$ around $E_{\rm F}$, we recently found that the ordered metallic compound $\mathrm{Ni}_3\mathrm{Ge}$, which crystallizes in the $L1_2$-ordered Cu$_3$Au structure, exhibits an enhanced Seebeck coefficient, $S\approx -80\,\mu$V\,K$^{-1}$, and a power factor of up to $11\,\mathrm{mW\,m^{-1}\,K^{-2}}$ due to intrinsic carrier filtering arising from phonon-mediated interband scattering \cite{garmroudi2025energy}. In this clean system, scattering is provided by phonons, which transfer mobile electrons from the R pockets of the Brillouin zone into more localized, partially flat bands forming tubular Fermi-surface sheets along the $\Gamma$--X directions. At sufficiently high temperatures ($T\approx 0.33\,\Theta_\text{D}$, where $\Theta_\text{D}$ is the Debye temperature), phonons with large wave vectors become thermally populated and can mediate scattering across substantial portions of the Brillouin zone. The resulting interband-scattering rate is therefore largely governed by the available final-state phase space, which is reflected in the total electronic density of states $D(E)$. Indeed, we showed that a model incorporating $\tau(E)\propto D^{-1}(E)$ reproduces the experimentally measured $S(T)$ of $\mathrm{Ni}_3\mathrm{Ge}$ remarkably well and is consistent with more sophisticated first-principles calculations of electron--phonon scattering within the relaxation-time approximation (RTA) \cite{cepellotti2022phoebe}. 
Deviations between these two models occur only at low temperatures $T\ll\Theta_\text{D}$ where phonons with large wave vectors are not thermally populated. While the comprehensive RTA calculations take this effect into account---and thus reproduce also the \textit{positive} Seebeck effect of \nige\ at low temperatures--- in this case the approximation $\tau(E)\propto D^{-1}(E)$ fails near $T\rightarrow 0$ because the full phase space of interband scattering is not available (see Fig.~4C in Ref.\,\cite{garmroudi2025energy}). We note, however, that in intermetallic systems usually all phonon modes are thermally populated at temperatures relevant for thermoelectric applications, in particular at $T\geq 300$~K, hence $\tau(E)\propto D^{-1}(E)$ remains a solid $descriptor$ and $predictor$ of metallic thermoelectrics.

Besides our first successful materials screening of metallic thermoelectrics~\cite{garmroudi2025energy}, there are other promising activities in this direction~\cite{li2025high,mehnert2026enhanced,hirata2026optimum}. 
These results motivate more materials screening endeavors searching for new metallic thermoelectrics based primarily on their electronic density of states. Calculating $D(E)$ is computationally inexpensive and substantially less demanding than performing first-principles transport calculations that explicitly account for scattering within the RTA. To identify additional high-performance $n$-type materials, we propose investigating compounds containing late transition metals from the Fe, Co, and Ni groups (orange box in \autoref{periodic-table}a). A useful chemical-design heuristic may be to combine these elements with more electropositive constituents, favoring electron-rich transition-metal sites and nearly filled $d$ shells. Conversely, to realize $p$-type metallic thermoelectrics as sketched in \autoref{scattering-DOS}g-i, materials containing early $d$ elements, such as Sc and Ti, may be promising candidates (yellow box in \autoref{periodic-table}a), particularly when combined with more electronegative constituents that favor electron-depleted $d$ states. In both cases, the relevant criterion is the position of the low-mobility $d$-band edge relative to $\mu$. While focusing on systems with almost completely filled/empty $d$ states are promising first steps, of course magnetism and other effects can result in steep $D(E)$ features (in relation to $k_\text{B}T$) even deep within the $d$ shell.

Finally, $f$-electron materials offer another promising class of candidates (magenta box in \autoref{periodic-table}a), as their narrow, relatively localized bands can selectively scatter and filter mobile carriers. However, the typically smaller energy scales associated with their narrow bandwidths may restrict substantial enhancements of $S$ to comparatively low temperatures. Nevertheless, intermediate-valence compounds such as $\mathrm{CePd}_3$ \cite{gambino1973anomalously} and $\mathrm{YbAl}_3$ \cite{rowe2002electrical} have long been known to exhibit large Seebeck coefficients and power factors even at room temperature. Predicting the degree of localization or itinerancy of $f$ electrons, however, remains challenging. Conventional density functional theory (DFT) calculations often fail to capture the relevant correlation effects, and reliable predictions of the Kondo hybridization within theoretical frameworks such as dynamical mean-field theory remain computationally demanding.

\begin{figure*}[ptb]
\centering
\includegraphics[width=0.97\textwidth]{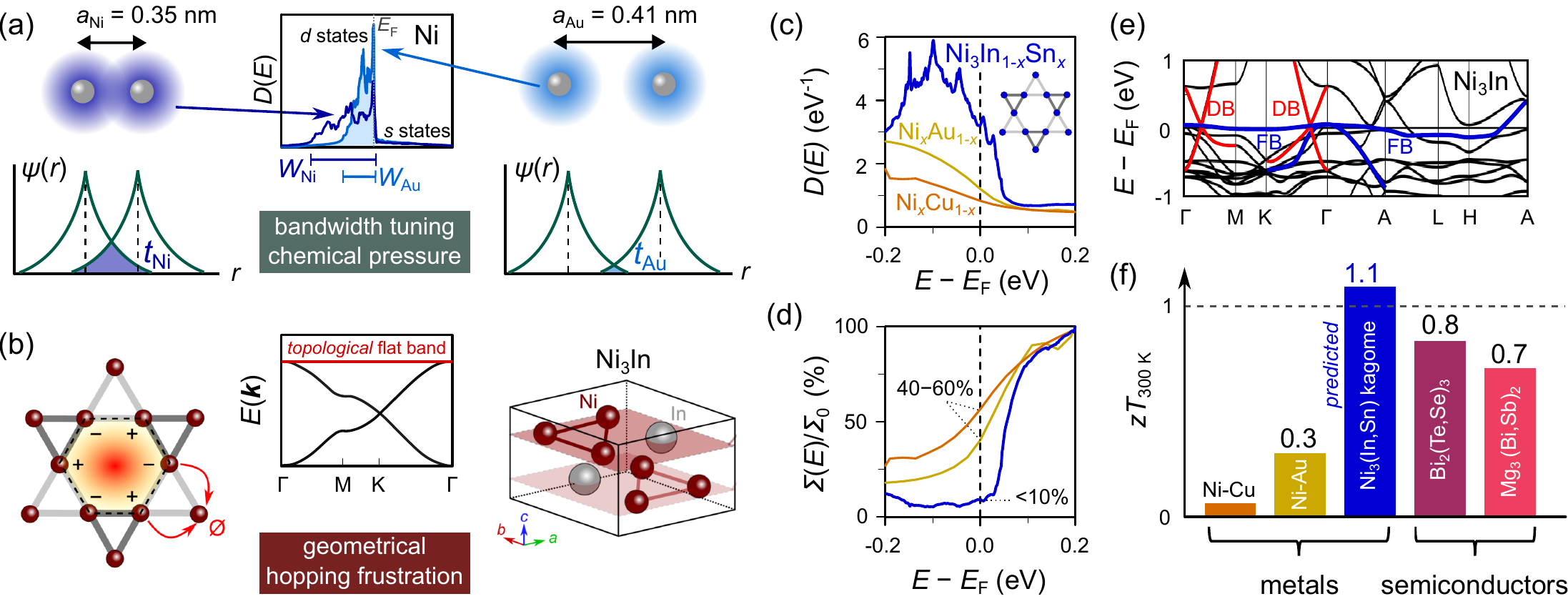}
\caption{\textbf{\sffamily Different routes towards enhanced interband scattering and increased thermoelectric performance in metals.} (a) 
Bandwidth tuning via chemical pressure can increase the DOS and its slope. In any material, the interatomic spacing $a$ determines the wave function overlap $t$, proportional to the bandwidth $W\propto t$. Ni $d$ states in a face-centered-cubic (\textit{fcc}) lattice narrow upon expanding $a$ from pure Ni (0.35~nm) to that of pure Au (0.41~nm), as seen in $D(E)$ calculated by DFT~\cite{Garmroudi2023}.
(b) A different route towards reduced bandwidth can be geometrical frustration. The kagome lattice, for instance, provides a well-known example where destructive interference of geometrically frustrated hopping pathways leads to flat bands. There are several materials adopting kagome lattices, such as the recently discovered bilayer kagome metal Ni$_3$In \cite{Ye2024}. (c,d) $D(E)$ and energy-dependent conductivity $\Sigma(E)\propto D^{-1}(E)$ scaled to its value 0.2\,eV above \EF, $\Sigma(E)/\Sigma_0=\Sigma(E)/\Sigma(0.2\,\text{eV})$, suggest an extremely sharp transport edge for the kagome metal \niinsn\ with a much stronger suppression of holes to 10\% of $\Sigma_0$ compared to \niau\ (40\% \cite{Garmroudi2023}) and \nicu\ (60\%). (e,f) Thus, scattering off the kagome flat bands (FB, dark blue in panel (e) in Ni$_3$In~\cite{Ye2024}) would result in an exceptionally large room-temperature $zT>1$ at 300~K~\cite{garmroudi2025topological} compared to $zT\approx 0.3$ in \niau.
}
\label{Ni-alloys}
\end{figure*}

\vspace*{0.2cm}
\noindent \textbf{\sffamily 4.\,\,\,BANDWIDTH TUNING}
\vspace*{0.2cm}

\noindent To further enhance the performance of metallic thermoelectrics, it will be crucial to identify materials and strategies that reduce the bandwidth of the states providing the scattering phase space, and particularly their dispersion near the band edges. In many materials, the bandwidth of the $d$ electrons is largely determined by the real-space overlap of their atomic orbitals. \autoref{Ni-alloys}a illustrates this effect for fcc Ni. With its experimental lattice parameter of approximately $0.35\,\mathrm{nm}$, Ni exhibits a relatively broad $d$-band manifold. Artificially expanding the Ni lattice in the DFT calculations to match the lattice parameter of Au ($a_\text{Au}\approx 0.41\,\mathrm{nm}$) substantially narrows the bandwidth and enhances the DOS near $E_\text{F}$ \cite{garmroudi2023high}. This behavior can be understood in terms of reduced transfer integrals and hopping amplitudes merely resulting from the smaller orbital overlap. A somewhat related effect occurs in compounds such as $\mathrm{Ni}_3\mathrm{Ge}$ and Pd$_3$Sn \cite{garmroudi2025energy,ahn2018coexistence}, as well as in certain Heusler compounds \cite{bilc2015low,garmroudi2022large} and perovskites \cite{rosner2001superconductivity,lee2009orbital}, where the arrangement of the transition-metal atoms can strongly suppress hopping between selected $d$ orbitals along particular crystallographic directions. This produces weakly dispersive bands and, in some cases, nearly flat bands over certain regions of reciprocal space. We refer to the abvove-mentioned cases as \emph{trivial} flat bands because their origin lies primarily in the spatial character of the atomic orbitals and their arrangement within the crystal structure, rather than in more intricate topological or correlation-driven mechanisms. Negative chemical pressure therefore offers a practical route to reduce the bandwidth. From a materials-design perspective, compounds in which the elements with the relevant low-mobility electrons are separated by relatively large effective interatomic distances are particularly promising, as the resulting weaker orbital overlap can suppress their mutual hybridization and narrow the associated bands. Another route may be to exploit weakly hybridizing impurity bands, which can form narrow peaks in the density of states as well \cite{garmroudi2022anderson,reumann2022thermoelectric,rogl2022understanding,parzer2024semiconducting,parzer2025mapping}.

A distinct route to bandwidth reduction exploits destructive interference of hopping amplitudes in geometrically frustrated lattices, such as kagome and pyrochlore structures, which have attracted considerable interest in the search for new quantum phases of matter \cite{ye2018massive,ortiz2019new,wakefield2023three,huang2024non,di2026kagome}. \autoref{Ni-alloys}b schematically illustrates the canonical two-dimensional kagome lattice, consisting of corner-sharing triangles. In a simple nearest-neighbor tight-binding model with a single orbital per site, destructive interference between hopping paths gives rise to so-called compact localized states, in which electrons are confined to individual hexagons (red shaded region in \autoref{Ni-alloys}b). These states are a manifestation of collective quantum interference on the lattice and give rise to a FB in reciprocal space, often referred to as a topological flat band\,\cite{kang2020topological,wang2024topological}.

A growing number of kagome metals have been investigated in recent years \cite{di2026kagome}. A particularly promising example is the bilayer kagome metal $\mathrm{Ni}_3\mathrm{In}$, in which a FB lies close to the Fermi energy \cite{ye2024hopping,gim2023fingerprints,souza2026origin}. As shown in \autoref{Ni-alloys}c,d, the resulting peak in the density of states and the associated suppression of $\Sigma(E)$ within our previously introduced interband-scattering model, $\tau(E)\propto D^{-1}(E)$, are considerably sharper and more pronounced in $\mathrm{Ni}_3\mathrm{In}$ than in the binary alloys on the fcc lattice discussed above \cite{garmroudi2025topological}. This highlights a genuine advantage of arranging Ni atoms on a kagome lattice rather than in a simple fcc structure as the resulting band structure (\autoref{Ni-alloys}e) provides a much sharper energy dependence of the carrier scattering phase space \cite{garmroudi2024high,garmroudi2025topological}. Comparing the relative drop in $\Sigma(E)$ in Ni$_3$In with group 10--11 alloys Ni$_x$Cu$_{1-x}$ and Ni$_x$Au$_{1-x}$, \autoref{Ni-alloys}d shows that below $E_\text{F}$ in Ni$_3$In $\Sigma(E)$ is suppressed  to a conductivity less than 10\,\% of $\Sigma_0$ (for which we took the value 0.2\,eV above $E_\text{F}$ as a proxy), whereas the reduction amounts to only 60\,\% and 40\,\% in Ni$_x$Cu$_{1-x}$ and Ni$_x$Au$_{1-x}$, respectively. In principle, this should translate into a substantially larger Seebeck coefficient and, consequently, a higher $zT$. Indeed, our calculations within the simple interband-scattering model yield exceptionally large values of $zT$, exceeding unity already at room temperature, which would be competitive with state-of-the-art semiconductors, such as Bi$_2$Te$_3$- and Mg$_3$Bi$_2$-based systems (\autoref{Ni-alloys}f). Crucially, even within the more sophisticated RTA calculations, the Seebeck coefficient remains remarkably large, with $|S|>100\,\mu\mathrm{V\,K^{-1}}$. 
This high thermoelectric potential, however, is not readily accessible in polycrystalline Ni$_3$In as has been studied in Ref.~\cite{garmroudi2025topological}.
Recent theoretical work has shown that additional quantum-tunneling processes associated with the Dirac-like bands in $\mathrm{Ni}_3\mathrm{In}$ introduce an electron--hole-symmetric contribution beyond the Boltzmann transport framework. Ultimately, this additional conductivity from \textit{quasi-optical} transitions \textit{bypasses} the flat-band imprinted sharp drop of $\Sigma(E)$ and, thus, suppresses $|S|$\cite{garmroudi2025topological}. Since these Dirac-like bands are confined to the $k_z=0$ plane and therefore contribute most strongly to in-plane transport in the $ab$ plane, however, their detrimental effect on the Seebeck coefficient may be reduced in out-of-plane measurements on single crystals along the $c$ axis.\\

\vspace*{0.2cm}
\noindent \textbf{\sffamily 5.\,\,\,THEORETICAL LIMITS OF PERFORMANCE}
\vspace*{0.2cm}

\begin{figure}[ptb]
\centering
\includegraphics[width=1\columnwidth]{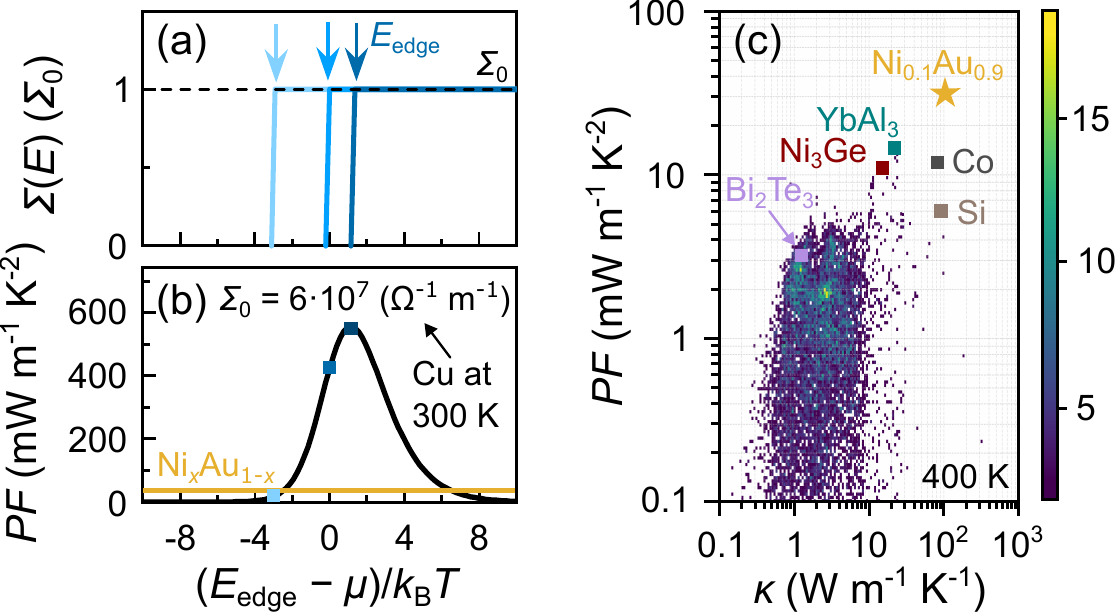}
\caption{\textbf{\sffamily Theoretical upper limit of the thermoelectric power factor.} (a) The mathematically optimal energy dependence of the transport function for maximizing the power factor is a step function, $\Sigma(E)=\Sigma_0\theta(E-E_{\rm edge})$. Step functions with different band-edge positions relative to the chemical potential, $(E_{\rm edge}-\mu)/(k_{\rm B}T)=-3$, 0, and 1.15, are shown. (b) Assuming $\Sigma_0=6\cdot10^7$\,$\Omega^{-1}$\,m$^{-1}$, corresponding to the room-temperature electrical conductivity of Cu, one of the best metallic conductors, yields a hypothetical upper bound of $PF\approx550$\,mW\,m$^{-1}$\,K$^{-2}$. (c) Experimental power factor versus thermal conductivity at 400\,K for 10,484 materials from the open Starrydata2 database. The color scale indicates the number of data points. Even in the semiconductors with the highest power factors, such as Heusler compounds \cite{he2016achieving,garmroudi2025recent}, the power factor rarely exceeds 10\,mW\,m$^{-1}$\,K$^{-2}$ \cite{he2016achieving,garmroudi2021boosting}, and most semiconductor values cluster around 2--3\,mW\,m$^{-1}$\,K$^{-2}$. Some metals, such as intermediate-valence YbAl$_3$ \cite{rowe2002electrical} or transition-metal systems like elemental Co \cite{watzman2016magnon} and Ni-based intermetallics \cite{garmroudi2023high,garmroudi2025energy}, exhibit substantially higher values, with the current record of 34\,mW\,m$^{-1}$\,K$^{-2}$ reported for Ni$_{0.1}$Au$_{0.9}$ \cite{garmroudi2023high}, which is still far below the maximum bound shown in panel (b).
 }
\label{PF-300K}
\end{figure}

\noindent What electronic structure offers the greatest thermoelectric performance? Since all electronic transport coefficients can be expressed as integrals over a single transport function $\Sigma(E)$ (see \autoref{Seebeck&conductivity} and \ref{transportintegral}), this question has attracted considerable theoretical interest for several decades. In 1996, Mahan and Sofo published their seminal paper ``The Best Thermoelectric'', in which they derived the optimal $\Sigma(E)$ profile for maximizing $zT$, showing that a delta-function-shaped transport distribution would yield the highest possible $zT$ at any given temperature \cite{Mahan1996}. Their calculations, however, relied on several simplifying assumptions, most notably the complete neglect of phonon heat transport, $\kappa_\text{ph}=0$, as well as any background contributions to $\Sigma(E)$ from other bands. It was subsequently shown that, under more realistic assumptions, the optimal transport function for maximizing $zT$ is instead a boxcar function, with $\Sigma(E)$ remaining finite within a given energy interval $\Delta$ around the Fermi energy (see \autoref{scattering-DOS}k) and dropping abruptly to zero outside it \cite{jeong2012best,park2021optimal}.

In contrast, the mathematically optimal transport function for maximizing the power factor is a step function of infinite width, $\Sigma(E)=\Sigma_0\theta(E-E_\text{edge})$ (\autoref{PF-300K}a) where $\theta(\epsilon)$ represents the heavy-side function and $\Sigma_0$ is a constant. The requirement for a finite width $\Delta$ of $\Sigma(E)$ (\autoref{scattering-DOS}k) only arises for maximizing $zT$ because restricting the energy window to a finite width serves to eliminate high-energy carriers that contribute disproportionately to heat transport, thereby reducing the Lorenz number to values well below the Sommerfeld value, $L\ll L_0$ \cite{serhiienko2026breaking}. Taking the best elemental metals, such as Cu, Ag, and Au, as a starting point, which exhibit the highest electrical conductivities and correspondingly largest values of $\Sigma(E)\approx\mathrm{const.}=\Sigma_0$ \cite{da2026high}, a natural question arises: how high could the thermoelectric performance be if only electrons (or holes) contributed to charge transport, such that a step-function-shaped transport distribution could be realized? \autoref{PF-300K}b illustrates this hypothetical scenario, for which we choose $\Sigma_0=6\cdot 10^7\,\Omega^{-1}$\,m$^{-1}$, corresponding to the experimental room-temperature electrical conductivity of Cu \cite{ho1983electrical}. For an ideal step function that drops instantaneously to exactly zero below an energy $E_\text{edge}$, we obtain a maximum power factor of $PF\approx550$\,mW\,m$^{-1}$\,K$^{-2}$. It is often stated that there is no fundamental upper bound on the power factor, which is technically correct. However, given that no known metal exhibits a room-temperature electrical conductivity that significantly exceeds $\approx6\cdot 10^7\,\Omega^{-1}$\,m$^{-1}$, we consider it highly unlikely that this hypothetical upper limit of $PF\approx550$\,mW\,m$^{-1}$\,K$^{-2}$ could ever be surpassed in practice. Nevertheless, this value is exceptionally high and even the current world-record power factor in Ni$_{0.1}$Au$_{0.9}$, $PF\approx34$\,mW\,m$^{-1}$\,K$^{-2}$ \cite{garmroudi2023high}, remains more than an order of magnitude below this theoretical limit (yellow line in \autoref{PF-300K}b), suggesting that considerable room for further improvement remains by engineering $\Sigma(E)$ toward this optimal profile.

In \autoref{PF-300K}c, we plot the power factor as a function of thermal conductivity for 10,484 different materials from the StarryData2 database \cite{katsura2019data,katsura2025starrydata}. The power factors of most semiconductors cluster around 2--3\,mW\,m$^{-1}$\,K$^{-2}$, while $PF\approx10$\,mW\,m$^{-1}$\,K$^{-2}$ appears to represent a realistic practical upper limit for conventional semiconducting materials \cite{garmroudi2021boosting,he2016achieving}. This raises two important questions: why does such a limit appear to exist for semiconductors, and why can certain metals exhibit substantially higher power factors? To understand this difference, we first need to consider the characteristic energy dependence of $\Sigma(E)$ in these two classes of materials.

In conventional semiconductors, where the Fermi level is situated near a band edge and a gap in the density of states, $\Sigma(E)$ vanishes within the gap and typically increases gradually above the band edge. In the vast majority of systems, this increase follows a linear or quasi-linear behavior $\Sigma(E)=aE$, where $a$ represents the slope of the transport function and directly determines the maximum achievable power factor at optimal doping level \cite{zevalkink2018practical,parzer2025seeband}. The slope $a$ is closely related to the electronic quality factor and weighted mobility frequently discussed in thermoelectric research. Within a single-parabolic-band approximation, $a$ depends inversely on the band effective mass, $m^*$, and directly on the valley degeneracy, $N_\text{v}$ \cite{wang2013material}. Achieving an ideal step function in $\Sigma(E)$ would therefore require either an infinitely small effective mass or an unrealistically large valley degeneracy. However, reducing $m^*$ generally closes the band gap, resulting in Dirac or Weyl semimetals rather than gapped electronic structures. At the same time, crystal symmetries and orbital degrees of freedom impose fundamental constraints on the maximum valley degeneracy that can be realized in a real material. Consequently, conventional semiconductors remain inherently limited by their finite slope of $\Sigma(E)$ near the band edge.

Metallic thermoelectrics that exploit interband scattering, on the other hand, operate under fundamentally different constraints. In these systems, the exceptionally sharp band edge of a flat band  can be imprinted onto the transport function $\Sigma(E)$ of the conduction electrons via scattering (see \emph{reductive} band engineering concept in \autoref{add-subtract}b). Consequently, $\Sigma(E)$ can increase extremely rapidly (see \autoref{Ni-alloys}d), much more sharply than in semiconductors and semimetals. While a large effective mass in a conventional semiconductor or semimetal does not translate into a steep increase of $\Sigma(E)$, the sharp density-of-states features of flat bands can be directly exploited in metallic thermoelectrics through interband scattering \cite{garmroudi2025topological}. This highlights a crucial advantage of metallic thermoelectrics: in semiconductors the entire profile of $\Sigma(E)$ is determined by the same conducting band(s), yielding fundamental limits as mentioned above, while in metals the energy dependence and shape of $\Sigma(E)$ are largely determined by the flat band that does not contribute to transport itself. Decoupling the need for high conductivity (i.e. finding materials with high $\Sigma_0$) and the tuning of scattering via localized states in metallic thermoelectrics therefore overcome the ``single-band" limitations of semiconductors.

\begin{figure*}[ptb]
\centering
\includegraphics[width=0.95\textwidth]{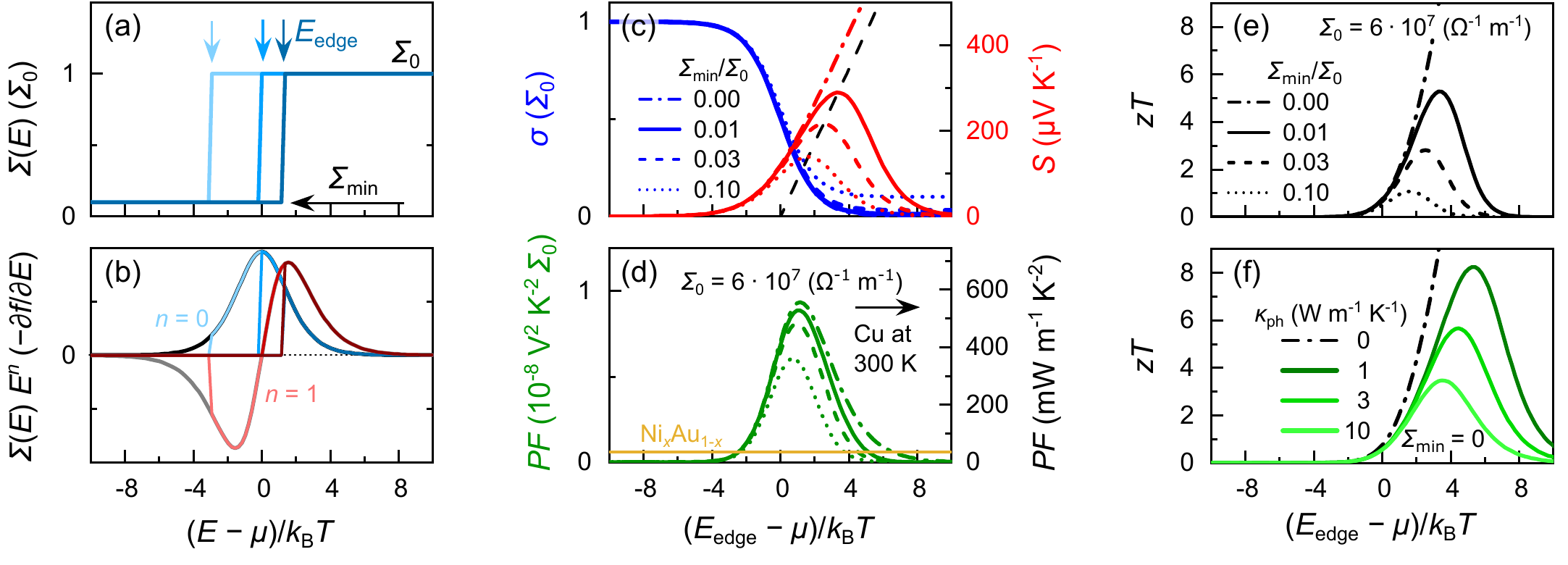}
\caption{\textbf{\sffamily Theoretical calculations of thermoelectric performance for a pseudo-step function.} (a) Step-shaped energy-dependent conductivity $\Sigma(E)$ with its high value $\Sigma_0$ above $E_\text{edge}$ and an incomplete suppression to $\Sigma_\text{min}$ at lower energies, which can be achieved by interband scattering (see Fig.\,2), resulting in a pseudo-step $\Sigma(E)$ function. (b) Integrands from nominator (antisymmetric) and denominator
(symmetric) of \autoref{Seebeck&conductivity} and \ref{transportintegral} corresponding to the $\Sigma(E)$ in (a) with different $E_\text{edge}$ positions. (c) While the electrical conductivity $\sigma$ crosses over continuously from $\Sigma_0$ to $\Sigma_\text{min}$ upon increasing $E_\text{edge}-\mu$ at constant temperature, the Seebeck coefficient forms a maximum that is suppressed to smaller values with increasing $\Sigma_\text{min}$. (d) Likewise, the peak in the power factor and (e) in the figure of merit $zT=S^2/L$ reduces with larger $\Sigma_\text{min}$. (f) For $\Sigma_\text{min}=0$, the deteriorating effect of the lattice thermal conductivity on $zT$ is displayed for $\kappa_\text{ph} = 1$, 3, and 10 W\,m$^{-1}$\,K$^{-1}$. Panels (d-f) employ $\Sigma_0=6\cdot 10^7\,\Omega^{-1}$\,m$^{-1}$, which corresponds to the electrical conductivity of Cu at 300~K \cite{ho1983electrical}.
}
\label{fundamendal-limits}
\end{figure*}

What are then the fundamental bounds on thermoelectric performance in metals?
Clearly, a principal limitation in metallic thermoelectrics is instead that scattering can strongly suppress $\Sigma(E)$ below its fundamental value, but generally cannot reduce it completely to zero (like in the band gap of a semiconductor, which gives rise to the large values of $S$).  In other words, $\Sigma(E)$ retains a small residual value, $\Sigma_\text{min}$. In the following, we therefore assess the implications of this residual conductivity by calculating the thermoelectric properties for a ``pseudo" step function, as summarized in \autoref{fundamendal-limits}.

For the special case where the position of the chemical potential coincides with the step edge, $E_\text{edge}=\mu$, and the residual conductivity vanishes, $\Sigma_\text{min}=0$, one obtains $|S|=2\ln{2}\,k_{\rm B}/e=119.5\,\mu$V\,K$^{-1}$, irrespective of the magnitude of $\Sigma_0$. As illustrated in \autoref{fundamendal-limits}c,d, shifting $E_\text{edge}$ to energies above $\mu$ results in a continuous decrease in $\sigma$ and an increase in $S$, as $\Sigma(E)$ becomes progressively depleted around the chemical potential. Crucially, for an ideal step function, the power factor reaches a maximum at $E_\text{edge}-\mu=1.15\;k_{\rm B}T$ (\autoref{fundamendal-limits}d and also \autoref{PF-300K}b), with its magnitude scaling with the fundamental conductivity $\Sigma_0$. As $\Sigma_\text{min}$ increases, a maximum also develops in $S$. Consequently, both the maximum achievable power factor and Seebeck coefficient are progressively suppressed. For a relative conductivity reduction $\Sigma_\text{min}/\Sigma_0=0.1$, which is realistic for Ni$_3$In (see \autoref{Ni-alloys}c) based on its $\tau(E)\sim D^{-1}(E)$, $PF_\text{max}$ would still reach around 360\,mW\,m$^{-1}$\,K$^{-2}$. This suggests that, although probably rare, there may exist materials with band structures allowing for even much larger power factors than those currently obtained in the best metallic thermoelectrics, such as Ni$_{0.1}$Au$_{0.9}$. To achieve this, one has to identify materials that host both (i) conduction bands with exceptionally high $\Sigma_0$, comparable to the pure group 11 elements, and also (ii) flat bands yielding large $D(E)$ with a sharp edge, as seen in Ni$_3$In.

Increasing $\Sigma_\text{min}/\Sigma_0$ further shifts both the maxima in $S$ and $PF$ towards smaller values of $E_\text{edge}-\mu$. Similar behavior is obtained for the thermoelectric figure of merit, $zT$, as shown in \autoref{fundamendal-limits}e, where phonon heat transport has been neglected ($\kappa_\text{ph}=0$ and $zT=S^2/L$). Naturally, to reach the \textit{metallic limit} in real materials, the electronic thermal conductivity must be sufficiently large to exceed phonon heat transport. Since $\kappa_\text{e}=L\sigma T$, this requires the electrical conductivity to satisfy $\sigma=\frac{\kappa_\text{e}}{LT}\gtrsim\frac{\kappa_\text{ph}}{LT}$. \autoref{fundamendal-limits}f illustrates the resulting thermoelectric performance for representative values of $\kappa_\text{ph}$, using the previously introduced idealized scenario with $\Sigma_0$\,$=$\,$6\cdot10^7$\,$\Omega^{-1}$\,m$^{-1}$, corresponding to the electrical conductivity of Cu at 300\,K. Remarkably, even for phonon thermal conductivities ten times larger than those experimentally measured in Ni$_x$Au$_{1-x}$ alloys, where $\kappa_\text{ph}/\kappa_\text{e}<0.01$\,\cite{garmroudi2023high}, an ideal step-function-shaped $\Sigma(E)$ would yield a $zT$ exceeding the current record values of approximately $zT\approx2$--3 in today's best semiconductors \cite{yan2022high}.

We conclude that the principal limitations of metallic thermoelectrics are currently the incomplete suppression of the residual conductivity, $\Sigma_\text{min}\rightarrow0$, and to a lesser extent the finite sharpness of the edge in $\Sigma(E)$ with respect to k$_\text{B}T$. The latter, in contrast, represents a much more significant limitation in conventional semiconductors. Both limitations ultimately call for improved electronic structure engineering and can be addressed through bandwidth tuning of the low-mobility states, specifically by further narrowing the bandwidth (see \autoref{Ni-alloys}c,d), for example, via geometrical frustration \cite{garmroudi2025topological} or orbital-selectively quenched hopping \cite{garmroudi2025energy} as discussed in section\,4.

\vspace*{0.2cm}
\noindent \textbf{\sffamily 6.\,\,\,CONCLUSIONS AND OUTLOOK}
\vspace*{0.2cm}

\noindent Thermoelectricity was first discovered and studied in simple metals \cite{seebeck1822ueber,seebeck1895magnetische}, and thermoelectric phenomena played a central role in understanding the electronic structure of transition metals and their alloys \cite{mott1936resistance,blatt1976thermoelectric} as well as of $f$-electron materials \cite{maekawa1986thermopower,fischer1989thermoelectric,behnia2004thermoelectricity}. Since the mid-20th century, however, research has shifted predominantly toward semiconductors \cite{ioffe1932problem,ioffe1959semiconductor}, which now reach figures of merit of $zT=2-3$. Their implementation in real applications nevertheless remains challenging due to device-related issues such as machinability, contact formation, and mechanical robustness \cite{yan2022high}. Moreover, semiconductors require very low lattice thermal conductivities as heat transport is usually dominated and limited by phonons. Unfortunately, ultralow $\kappa_\text{ph}$ often goes hand in hand with decreased material stability. Metals, on the other hand, display optimal heat transport in the sense that their high electrical conductivity ensures $\kappa_\text{e}>\kappa_\text{ph}$ owing to the WF law, so that no extensive tuning of $\kappa_\text{ph}$ is needed. For any given Seebeck coefficient, the largest possible figure of merit is then $zT=S^2/L$, and the multidimensional thermoelectric optimization problem reduces to the challenge of obtaining a large Seebeck effect.

In this Account, we have discussed electronic interband scattering as a promising strategy to achieve this goal. Interband scattering selectively filters out carriers with energies corresponding to the overlap of two or more bands. This concept is most effective if one band has a high mobility, and in particular a high conductivity, while the other has a large density of states but low conductivity. In practice, this can be realized by looking for systems where broad, partially filled bands overlap with flat bands right below or above $E_{\rm F}$, i.e. almost completely filled or empty. So far, interband scattering-induced high thermoelectric performance has mostly been observed in Ni-based systems, where the almost fully filled Ni $d$ shell and the corresponding $d$ edge effectively filter out hole-type carriers below the Fermi level. This way, we recently discovered record-high power factors of $S^2\sigma\approx 34\,$mW\,m$^{-1}$\,K$^{-2}$ in simple binary Ni$_x$Au$_{1-x}$ alloys \cite{garmroudi2023high} and, motivated by this finding, power factors up to $11\,$mW\,m$^{-1}$\,K$^{-2}$ also in the ordered compound Ni$_3$Ge \cite{garmroudi2025energy}. Both systems reach near-room-temperature values of $zT\approx 0.3$ \cite{garmroudi2023high,garmroudi2025energy}, which still falls short of the best semiconductors such as Bi$_2$Te$_3$. Higher performance is predicted for kagome metals based on Ni$_3$(In,Sn), where topological flat bands with even sharper density-of-states features emerge due to destructive phase interference of hopping paths~\cite{garmroudi2025topological}. In polycrystals, however, the room-temperature performance of these systems so far only reaches $PF\approx 5\,$mW\,m$^{-1}$\,K$^{-2}$ and $zT\approx 0.1$ \cite{garmroudi2024high,mehnert2026enhanced} although high performance may be recovered along distinct crystallographic axes.

Finally, we derived theoretical limits for the thermoelectric performance of metals. A step-like transport distribution function $\Sigma(E)$ is the mathematical optimum for the power factor. Such a profile is unrealistic in semiconductors, where the slope of $\Sigma(E)$ at the band edge is limited by the effective mass and valley degeneracy. Metallic thermoelectrics, on the other hand, can realize a pseudo-step function via interband scattering off flat or partially flat bands, in which $\Sigma(E)$ falls abruptly from a high value $\Sigma_0$ to a residual conductivity $\Sigma_\text{min}$. Assuming realistic values of $\Sigma_0$ and $\Sigma_\text{min}/\Sigma_0$, the current record power factor of $PF\approx 34\,$mW\,m$^{-1}$\,K$^{-2}$ in Ni$_x$Au$_{1-x}$ \cite{garmroudi2023high} is still more than an order of magnitude below the upper bound. The main remaining obstacles are the incomplete suppression of the residual conductivity, $\Sigma_\text{min}\to 0$, and, to a lesser extent, the finite sharpness of the edge in $\Sigma(E)$. Both call for improved electronic-structure engineering, in particular further bandwidth narrowing of the low-mobility states, e.g., via (negative) chemical pressure, geometrical frustration, or orbital-selectively quenched hopping. At the same time, it will be desirable to look for metals with high $\Sigma_0$ at one side of $E_\text{F}$, which is typically realized in systems with weak electron--phonon coupling, low levels of disorder, and ``clean" band structures featuring only few (to minimize interband scattering) but mobile bands---basically the ingredients enabling high conductivity in the group 11 elements Cu, Ag and Au.

Moreover, we envision that to assess the performance of metallic thermoelectrics, to understand their intrinsic limits, and to clarify the underlying mechanisms, it will be crucial to go beyond electrical transport measurements alone. Spectroscopic techniques will be invaluable for mapping the electronic structure of the most promising systems. Angle-resolved photoemission spectroscopy and optical conductivity measurements can reveal the position and width of the narrow or even flat bands as well as the scattering rates. Doping-dependent thermodynamic measurements, such as specific heat, and nuclear magnetic resonance spectroscopy are sensitive to the density of states at the Fermi level and can thus experimentally map out the energy-dependent $D(E)$, which is key to understanding and predicting performance. Combined with computational screening of $D(E)$, which is considerably cheaper than accurate first-principles transport calculations, these experiments can guide the search for new $n$- and $p$-type metallic thermoelectrics.

Beyond the materials-physics perspective, metals offer several device-related advantages over semiconductors. Their mechanical robustness and machinability, as well as the ease of forming low-resistance electrical contacts, may considerably simplify device fabrication and improve long-term reliability. In addition, the combination of a high power factor and a high thermal conductivity becomes an asset in applications where heat is pumped along its natural flow direction, from the hot toward the cold side \cite{zebarjadi2011power,adams2019active}. Examples include active cooling of microchips and other forms of thermal management, where high-\textit{PF}, high-$\kappa$ metallic thermoelectrics could provide efficient and compact solutions. We anticipate that the interplay of synthesis (including single-crystal growth), advanced spectroscopic probes, and newly emerging theoretical tools will help reopen metals as a versatile class of thermoelectric materials and expand the design space beyond the conventional semiconductor-centered paradigm.


\end{document}